\documentclass[11pt,a4paper,oneside,notitlepage]{article}
\pdfoutput=1
\usepackage{jheppub}

\usepackage[colorlinks=true,citecolor=blue,linkcolor=blue]{hyperref}
\usepackage[T1]{fontenc}
\usepackage[normalem]{ulem}
\usepackage{amsmath,amssymb}
\usepackage{mathtools}
\usepackage{epsfig}
\usepackage{graphicx} 
\usepackage{grffile} 
\usepackage{url}
\usepackage{color}
\usepackage{multirow}
\usepackage{placeins}
\usepackage[dvipsnames]{xcolor}
\usepackage{epstopdf}
\usepackage{siunitx}
\usepackage{enumitem}
\usepackage{cleveref}
\usepackage{lipsum}
\usepackage{gensymb}
\usepackage{xspace}
\usepackage{titlesec} 
\usepackage{booktabs} 
\usepackage{subfigure}
\usepackage{tabularx}
\usepackage[subfigure,titles]{tocloft} 

\allowdisplaybreaks

\newcommand{\fl}{\frak{l}} 
\newcommand{\Mx}{M_\text{ext}} 
\newcommand{\dSc}{d_\text{Schw}}

\keywords{}

\begin{document}

\title{Probing Regular Black Holes Through Their Explosions}

\author[a]{Michael J.~Baker,}   
\author[a]{Joaquim Iguaz Juan,}  
\author[a]{Aidan Symons,}
\author[a]{Andrea Thamm}     

\emailAdd{mjbaker@umass.edu}  
\emailAdd{jiguazjuan@umass.edu}
\emailAdd{asymons@umass.edu} 
\emailAdd{athamm@umass.edu}

\affiliation[a]{Department of Physics, University of Massachusetts Amherst, MA 01003, USA}

\date{\today}


\newpage

\abstract{
The Schwarzschild metric, which describes the spacetime of a non-rotating, uncharged black hole, has a curvature singularity at the origin.  Proposals to regularise this singularity modify the event horizon and the predicted Hawking radiation spectra. In this work we consider the regularised Bardeen, Hayward, Simpson-Visser and D'Ambrosio-Rovelli spacetime metrics, assuming self-similar or remnant evolution. We simulate the expected photon spectra of these regular black holes and compute the constraints that could be placed on these metrics if an exploding Schwarzschild black hole were observed by the gamma-ray observatories HAWC or CTA
South. We find that an explosion at a distance of 0.01 -- 1\,pc could probe regularising parameters $\frak{l} \gtrsim 0.1$ and $M_\text{ext} \gtrsim 10^6$\,g in the self-similar and remnant scenarios, respectively.
}

\maketitle
\section{Introduction}
\label{sec:Introduction}

Since the 2015 detection of gravitational waves produced by the merger of two black holes~\cite{LIGOScientific:2016aoc} and the 2019 direct images of supermassive black holes obtained by the Event Horizon Telescope~\cite{EventHorizonTelescope:2019dse}, there has been considerable interest in the observational characteristics of black holes. In recent years there has also been renewed interest in Primordial Black Holes (PBHs), which were formed shortly after the big bang. Unlike black holes formed from stellar collapse, PBH masses are not fixed to the stellar mass scale. PBHs could have formed with masses anywhere from 10$^5$\,g up to around 10$^{50}$\,g (see Refs.~\cite{Carr:2020gox,Carr:2020xqk,Carr:2026hot,Auffinger:2022khh} for recent reviews of PBHs). With a partial synthesis of general relativity and quantum mechanics, Hawking argued in 1974 that black holes radiate particles with quasi-thermal spectra~\cite{Hawking:1974rv,Hawking:1975vcx} and that the associated temperature is inversely proportional to the black hole mass. As a Schwarzschild black hole loses mass its temperature increases, leading to a runaway evaporation ultimately culminating in an explosion. If Schwarzschild PBHs were formed with masses around $\mathcal{O}(10^{15})$\,g and radiate only Standard Model particles then they should be exploding today.\footnote{PBHs formed with non-zero angular momentum or electric charge would efficiently shed their angular momentum and charge and quickly become Schwarzschild black holes by the time they explode in the present universe~\cite{page:1976ratesII}.}

Despite its many successes, general relativity predicts that black hole spacetimes are geodesically incomplete and in the known exact solutions this incompleteness takes the form of a genuine curvature singularity~\cite{Penrose:1964wq,Hawking:1970zqf,Hawking:1973uf}. In particular, the black hole metrics typically used to describe realistic gravitationally collapsed objects, e.g., the Schwarzschild and Kerr metrics, have curvature singularities in their interiors (a point for Schwarzschild, a ring for Kerr). Quantum gravitational effects, which become important at scales approaching the Planck length, may smear the singularity into a core of finite size and regular curvature~\cite{Bardeen,Dymnikova:1992ux,Hayward,SimpsonVisser1:2018tsi}.\footnote{Such cores generically possess an inner horizon, whose stability under perturbations remains an open question~\cite{Poisson:1990eh,Carballo-Rubio:2018jzw,Carballo-Rubio:2021bpr}.} Black holes with singularity-free interiors of this kind are called Regular Black Holes (RBHs) (see, e.g., Refs.~\cite{Ansoldi:2008jw,Nicolini:2008aj,Sebastiani:2022wbz,Torres:2022twv,Lan:2023cvz} for reviews). While a fully consistent, experimentally verified theory of quantum gravity demonstrating such a resolution is still lacking, there is a growing literature studying phenomenological aspects of regular black holes (see, e.g., Refs.~\cite{Calza1,Calza2,Calza3,Davies:2024ysj,Khodadi:2025icd,Loc:2025mzc,Du:2026vxw,Asmanoglu:2025agc,Boos:2026fab}).

Regular black holes are phenomenologically different from Schwarzschild black holes in several ways. For instance, the temperature of an RBH is typically lower than that of a Schwarzschild black hole of equal mass~\cite{Nicolini:2008aj,Ansoldi:2008jw}. Furthermore, the spectral shapes of the instantaneous Hawking radiation (encoded in the greybody factors) are altered by the regularity of the metric. Both the instantaneous Hawking spectrum and the time-evolution of a regular black hole differ from that of an equal mass Schwarzschild black hole. In this work, we consider a scenario in which a nearby PBH explodes within the field of view of a gamma-ray telescope and ask whether the explosion of a regular black hole could be distinguished from a Schwarzschild explosion, effectively probing the regularity of the exploding black hole. We consider several regular black hole metrics for which the Hawking radiation is well understood (these are a subset of the metrics studied in~\cite{BlackHawkV3}). Recent work has explored the possibility that the dark matter could be comprised of light, regular PBHs~\cite{Calza1,Calza2,Calza3,Davies:2024ysj,Khodadi:2025icd}. Since regular black holes evaporate slower and have a lower temperature than Schwarzschild black holes, indirect constraints arising from the evaporation of a population of PBHs could be relaxed.  This means that a population of regular black holes with a mass $\gtrsim 1\times10^{16}$\,g could constitute 100\% of dark matter (while for Schwarzschild black holes the lower bound is $\gtrsim 8\times10^{16}$\,g).  Our study of an individual regular black hole explosion complements these studies of how such indirect constraints on regular PBHs would differ from those of Schwarzschild PBHs.  We find that despite an event horizon hiding the core of a regular black hole, a future observation of a black hole explosion by either the currently operational HAWC or the upcoming CTA South gamma-ray telescopes would provide an effective probe of black hole regularity.

Note that while indirect constraints seem to imply that direct observation of a black hole explosion is very unlikely, this conclusion rests on several assumptions and does not apply if, e.g., beyond the Standard Model physics changes the evolution of the black hole from its formation (most likely in the early universe) to shortly before its final explosion~\cite{Baker:2025zxm,Baker:2025cff}.  Previous work has considered the extent to which various beyond the Standard Model scenarios could be probed in an explosion~\cite{Baker:2021btk,Baker:2022rkn,ProbingDarkectors,Boluna:2023jlo,Cacciapaglia:2026lwd}.  

This paper is structured as follows: in \cref{sec:RegularBHs} we discuss the regular black hole metrics we consider, derive the photon spectra and compute the time evolution of the RBHs. In \cref{sec:gamma-ray-observatories} we give an overview of current and future gamma-ray observatories.
In \cref{sec:analysis} we discuss the expected signal from an RBH and present details of our statistical analysis.
\Cref{sec:ResultsAndDiscussion} is dedicated to a discussion of our results and \cref{sec:conclusions} contains the conclusions. 
\Cref{sec:AppendixA} provides details for several exact computations.

\section{Regular Black Holes}
\label{sec:RegularBHs}

In this section we introduce the regular spacetimes we study in this work, which were recently included in \texttt{BlackHawk v3.0}~\cite{BlackHawkV3}. We describe their metrics, the time-dependent photon spectra produced by the Hawking radiation of RBHs, and we discuss two models for the time evolution of RBHs. Throughout this work we use units where $\hbar=c=G_N=k_B=1$.\footnote{We also follow the conventions of Ref.~\cite{BlackHawkV3} with the exception that we swap the definitions for the functions $F(r)$ and $G(r)$ following Refs.~\cite{Calza1,Calza2,Calza3}.}

\subsection{Metrics, Radii and Temperatures}

In general relativity, the gravitational collapse of matter leads to singularities, which are widely expected to be avoided in a quantum theory of gravity. Since we do not yet have such a theory, numerous models have been developed which replace the singularity with a regular spacetime region. These models are motivated by a diverse set of theoretical considerations, but in this work we will simply consider a range of metrics as phenomenological regularisation prescriptions. The metrics we consider can be written as
\begin{align}
    ds^2
    =
    -F(r)dt^2
    +
    \frac{dr^2}{G(r)}
    +
    H(r)d\Omega^2
    \,,
\end{align}
where $t$ and $r$ are the time and radial coordinate, respectively, $d\Omega^2 = d\theta^2 + \sin^2 \theta d\phi^2$ is the metric on the 2-sphere (in terms of polar, $\theta$, and azimuthal, $\phi$, angle) and $F(r)$, $G(r)$ and $H(r)$ are functions that satisfy the asymptotic-flatness conditions
\begin{align}
    \begin{pmatrix}F(r) \\G(r) \\H(r)\end{pmatrix}
    \sim
    \begin{pmatrix}1 \\1 \\r^2\end{pmatrix}
     \text{ as }r\to\infty\,.
\end{align}
Note that the Schwarzschild metric corresponds to $F(r)=G(r)=1-\dfrac{2M}{r}$ and $H(r)=r^2$, where $M$ is the mass of the black hole.  The Hawking temperature is then~\cite{BlackHawkV3}
\begin{align} \label{eq:temperature}
    T
    =
    \frac{1}{4\pi}
    \sqrt{\frac{G(r)}{F(r)}}
    \frac{d F(r)}{dr}
    \Bigg|_{r=r_H} \,,
\end{align}
where $r_H$ is the radius of the outermost horizon.

\begin{table}[ht]
\footnotesize
\centering
\renewcommand{\arraystretch}{2} 
\begin{tabularx}{\textwidth}{ccccc}
\hline\hline
  & \text{Bardeen} & \text{Hayward} & \text{Simpson-Visser} & \text{D'Ambrosio-Rovelli} \\
\hline 
$F(r)$ & $1-\dfrac{2Mr^2}{(r^2+l^2)^{3/2}}$ & $1-\dfrac{2Mr^2}{r^3+2M l^2}$ & $1-\dfrac{2M}{\sqrt{r^2+ l^2}}$ & $1-\dfrac{2M}{\sqrt{r^2 + l^2}}$ \\
$G(r)$ & $F(r)$ & $F(r)$ & $F(r)$ & $\dfrac{F(r)}{1+\dfrac{l}{\sqrt{r^2 + l^2}}}$ \\
$H(r)$ & $r^2$ & $r^2$ & $r^2 + l^2$ & $r^2 + l^2$ \\
$\fl$ & $\dfrac{3\sqrt{3}}{4}
\dfrac{l}{M}$ & $\dfrac{3\sqrt{3}}{4}
\dfrac{l}{M}$ & $\dfrac{l}{2M}$ & $\dfrac{l}{2M}$ \\
$r_H$ & $2Mr_H^2 = \left(r_H^2 +\dfrac{16}{27}M^2\fl^2\right)^{3/2}$ & $r_H^3 = 2M r_H^2 -\dfrac{32}{27}M^3\fl^2$ & $2M\sqrt{1-\fl^2}$ & $2M\sqrt{1-\fl^2}$ \\
$T$ & $ \dfrac{1}{4\pi r_H}\dfrac{r_H^2 - \frac{32}{27}M^2\fl^2}{r_H^2 + \frac{16}{27}M^2\fl^2}$ & $\dfrac{1}{4\pi r_H}\left(1-\dfrac{16}{9}\dfrac{M^2\fl^2}{r_H^2}\right)$ & $\dfrac{\sqrt{1-\fl^2}}{8\pi M}$ & $\dfrac{\sqrt{1-\fl}}{8\pi M}$ 
\vspace{0.1cm}\\ 
\hline \hline
\end{tabularx}
    \caption{Summary of the RBH metrics we consider in this work.  $M$ is the mass of the black hole, $l$ is the regularising parameter and $\fl = l/l_\text{max}$.  For Bardeen and Hayward spacetimes, the outermost horizon radius $r_H$ is obtained by solving the given equation. Expressions for the Bardeen and Hayward horizons are given in \cref{sec:AppendixA}.}
    \label{tab:Metrics}
\end{table}

The different regularisation prescriptions all introduce a regularising parameter, $l$, which ranges from 0 to some maximum value, $l_\text{max}$.  Following~\cite{BlackHawkV3}, we define a dimensionless extremality parameter 
\begin{equation}
    \frak l \equiv \frac{l}{l_\text{max}} \, \in[0,1] \,.
\end{equation}
For all metrics we consider, $\frak l=0$ recovers the Schwarzschild metric and $\fl=1$ yields a metric that is extremal.  For all considered metrics the Hawking temperatures and greybody factors vanish in the limit $\fl\to1$.  \Cref{tab:Metrics} summarises the metrics considered in this work, which are the Bardeen~\cite{Bardeen}, Hayward~\cite{Hayward}, Simpson-Visser~\cite{SimpsonVisser1:2018tsi} and D'Ambrosio-Rovelli~\cite{DR1,DR2} spacetimes.  We choose these particular scenarios since the greybody factors are provided by \texttt{BlackHawk}~\cite{BlackHawkV3}. Ref.~\cite{BlackHawkV3} also discusses Peltola-Kunstatter Black Bounces~\cite{PK1,PK2} and Babichev-Charmousis-Leh\'ebel Black Holes~\cite{BCL}.  An observation of a Peltola-Kunstatter Black Bounce would appear very similar to the Schwarzschild scenario so we do not expect observation of an explosion to be able to set good constraints on this scenario.  For Babichev-Charmousis-Leh\'ebel, the time evolution is more complicated and does not simply fit into the self-similar and remnant cases we discuss below.

The Bardeen~\cite{Bardeen} and Hayward~\cite{Hayward} metrics describe spacetimes where the Schwarzschild curvature singularity at $r=0$ is replaced by a de Sitter core. Expanding about $r\to0$, both metrics take the form of de Sitter space in static coordinates, with effective cosmological constants $\Lambda_\text{dS} =\frac{6M}{l^3}$ and $\frac{3}{l^2}$, respectively (where we denoted both regularisation scales by the common $l$).

The Simpson-Visser (SV) spacetime~\cite{SimpsonVisser1:2018tsi} with $0<\fl<1$ describes a regular black hole possessing an outer and an inner horizon, in which the curvature singularity is replaced by a `bounce' at $r=0$. An infalling observer would therefore not encounter a singularity but instead pass through a one-way spacelike throat and emerge into a second asymptotically flat spacetime. For $\fl>1$, no horizon is present and the SV spacetime describes a two-way traversable wormhole instead of a black hole-like object, while the limiting case $\fl=1$ corresponds to a one-way wormhole with a null throat. We will restrict our attention to the $\fl\in[0,1)$ case,  where $\fl=0$ recovers the singular Schwarzschild solution.

The D'Ambrosio-Rovelli (DR) spacetime~\cite{DR1,DR2} is motivated by loop quantum gravity and was not originally developed to regularise the singularity. Rather, it provides an extension of the Schwarzschild geometry through $r=0$, across which infalling matter passes into a white hole region, offering a possible mechanism for resolving the information loss paradox. Although the curvature invariants are not bounded, the resulting spacetime is geodesically complete, and is thus regular in this weaker sense.

\begin{figure}
    \centering
    \includegraphics[width=0.49\linewidth]{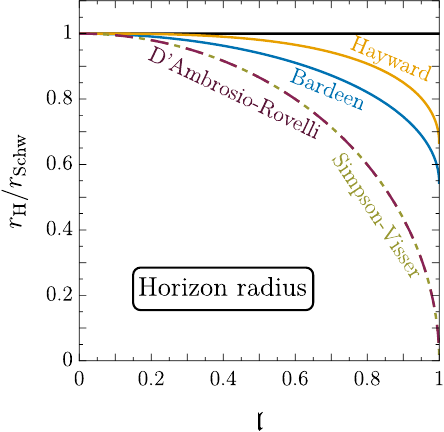}
    \includegraphics[width=0.49\linewidth]{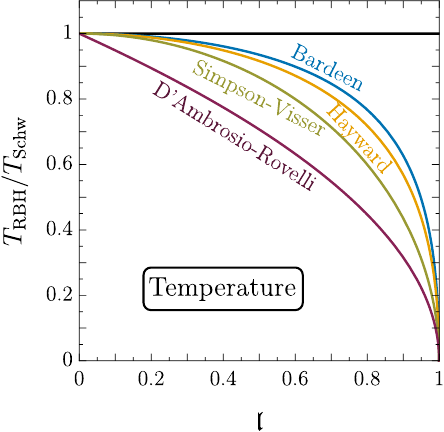}
    \caption{Horizon radius (left) and temperature ratios (right) of Bardeen (blue), Hayward (yellow), Simpson-Visser (green) and D'Ambrosio-Rovelli (purple) RBHs with an equal mass Schwarzschild black hole (black).}
    \label{fig:Temperatures}
\end{figure}

The outer horizon radius and Hawking temperature of an RBH depend on its mass, $M$, and extremality parameter, $\fl$. In \cref{fig:Temperatures} (left) we show the ratio of the RBH horizon radius to the radius of an equal mass Schwarzschild black hole.\footnote{The Bardeen and Hayward horizon radii are the largest real, positive solutions of the algebraic equations shown in \cref{tab:Metrics}. While exactly solvable, the resulting expressions are somewhat cumbersome and we relegate them to \cref{sec:AppendixA}.}
We see that all horizon radii reduce to the Schwarzschild radius as $\fl\to0$. In the extremal limit as $\fl\to1$ the Simpson-Visser and D'Ambrosio-Rovelli horizon radii vanish, and the Bardeen and Hayward radii approach the non-zero values $r_H/r_\text{Schw}\to\left(\frac{2}{3}\right)^{3/2}$ and $\frac{2}{3}$, respectively.

In \cref{fig:Temperatures} (right) we show the RBH temperatures for the various metrics normalized to the temperature of an equal mass Schwarzschild black hole, $T_\text{Schw}=1/8\pi M$. We see that in all cases the regular black holes are colder than a Schwarzschild black hole. At $\fl=0$ the temperatures recover the Schwarzschild temperature, and in the limit $\fl\to1$ the temperatures all vanish. For $0<\fl<1$, the Bardeen and Hayward RBHs have similar temperatures and are hotter than the other RBHs, while the D'Ambrosio-Rovelli RBH is the coldest. For all metrics we consider, the ratios $r_H/r_\text{Schw}$ and $T_\text{RBH}/T_\text{Schw}$ are independent of $M$ and depend only on $\frak l$.

\subsection{Photon Spectra}

In this work we will consider the photon signal from an exploding black hole.  An RBH will Hawking radiate primary particles, labelled $i$, at a rate
\begin{align}\label{eq:Primary_Rate}
    \frac{d^2N^i_p}{dEdt}
    =
    \frac{n^i_\text{dof}}{2\pi}
    \frac{\Gamma^i(M,E,s_i,\fl)}{e^{E/T}\pm1},
\end{align}
where $n^i_\text{dof}$ is the number of degrees of freedom of species $i$, $\Gamma^i$ is its greybody factor (which depends on the mass $M$ of the RBH, the energy $E$ of the emitted particle, the spin $s_i$ of the particle, and the extremality parameter $\fl$). Each black hole metric has its own set of greybody factors and we use the values tabulated in the \texttt{BlackHawk} code~\cite{BlackHawkV3}.  The denominator contains a minus sign for bosons or a plus sign for fermions. In this work we will consider RBHs in the final $10^3$\,s before the black hole temperature spikes, during which their temperatures are high enough that we can approximate all the Standard Model (SM) particles as massless.  In the remnant scenario we only consider $\fl \leq 0.99$, and we have checked that in this range the SM particle masses remain $\lesssim T$. In this work we assume that the only particles relevant for the observational aspects of black hole evaporation are the SM particles.

\Cref{eq:Primary_Rate} describes the primary spectra of particles directly radiated by the RBH. However, emitted particles typically undergo fragmentation, hadronisation and/or decay. The total photon spectrum is given by
\begin{align}\label{eq:TotalRate}
    \frac{d^2N_{\text{total}}^\gamma}{dtdE}
    &=
    \mathcal{A}^{\gamma\to \gamma}(E)
    \frac{d^2N_p^\gamma}{dtdE}
    +
    \mathcal{A}^{{Z^0}\to \gamma}(E)
    \frac{d^2N_p^{Z^0}}{dtdE}
    +
    \sum_i
    \int_0^\infty
    \!dE'\,
    \frac{d^2N_p^i}{dtdE'}
    \frac{dN^{i\to \gamma}}{dE}(E,E')
    \,,
\end{align}
where $\mathcal{A}^{\gamma\to\gamma}$ is the fraction of primary photons that do not lose energy due to final state radiation, $\mathcal{A}^{Z^0\to\gamma}$ is the fraction of $Z^0$ bosons that convert to photons without losing energy, the sum in the last term is over all SM particle species $i$, and $\frac{dN^{i\to \gamma}}{dE}(E,E')$ is the number of photons with energy $E$ produced by a primary particle $i$ with energy $E'$ (which implies that $E'>E$). We obtain $\mathcal{A}^{i\to \gamma}$ and $\frac{dN^{i\to \gamma}}{dE}$ from the public code \texttt{HDMSpectra}~\cite{Bauer:2020jay}.

\begin{figure}[t]
  \centering
  \setlength{\tabcolsep}{5pt}
  \begin{tabular}{cc}
    \includegraphics[width=0.47\textwidth]{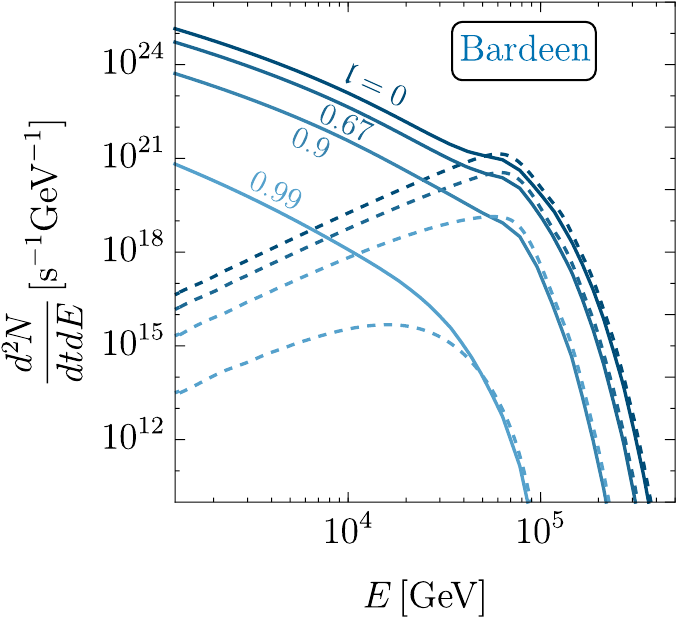} &
    \includegraphics[width=0.47\textwidth]{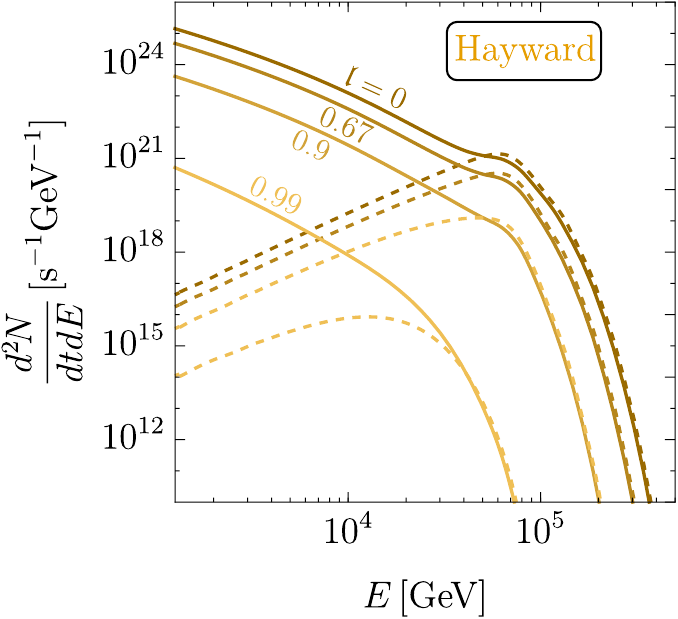} \\
    \includegraphics[width=0.47\textwidth]{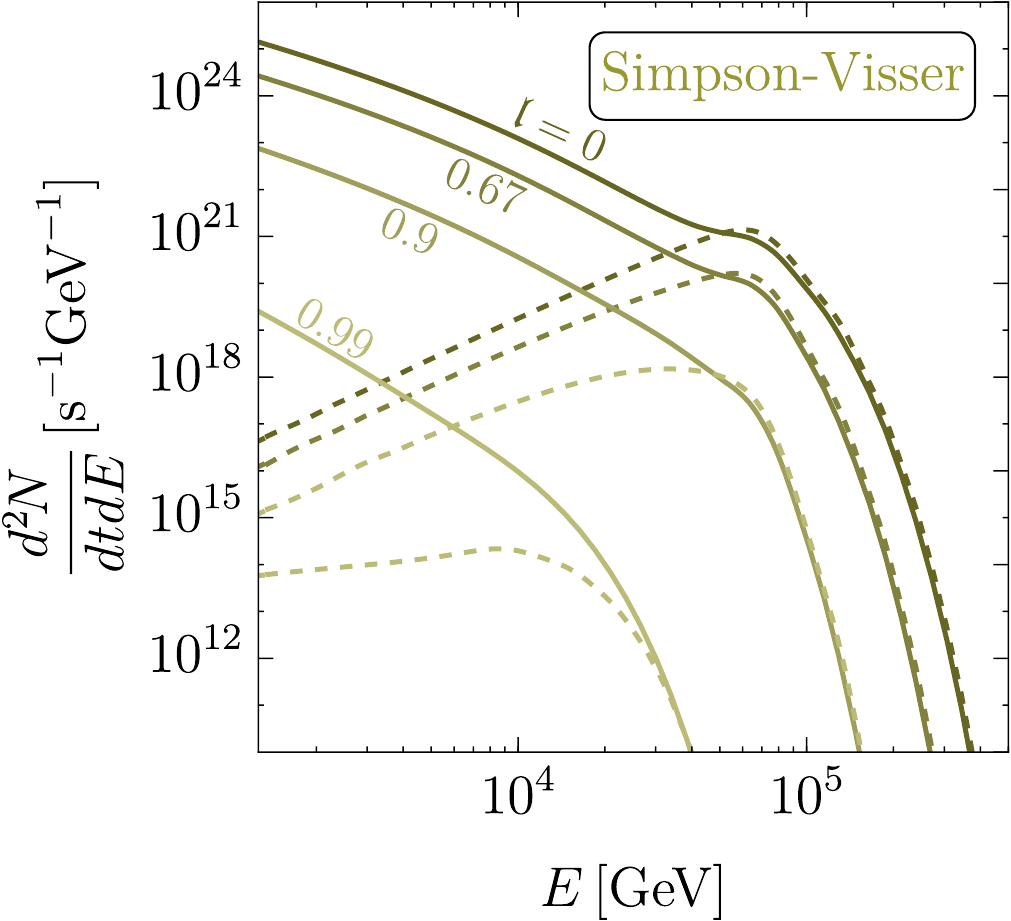} &
    {\includegraphics[width=0.47\textwidth]{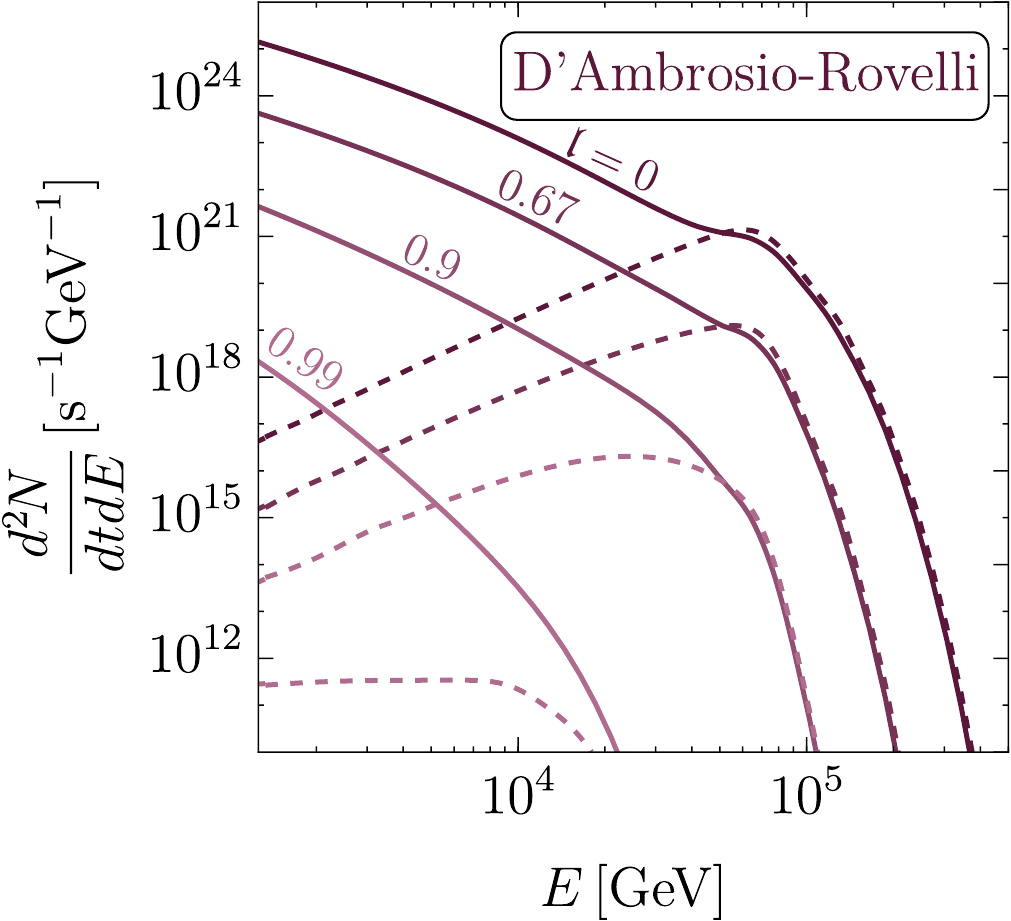}} \\
  \end{tabular}
  \caption{Instantaneous total (solid) and primary (dashed) photon spectra from RBHs with mass $M=10^9$\,g for $\fl=0,0.67,0.9,0.99$ for each metric.}
  \label{fig:Total_Spectra}
\end{figure}

In \cref{fig:Total_Spectra} we show the total spectra for RBHs with the different metrics we consider, with mass $M=10^9$\,g and dimensionless extremalities $\fl=0,0.67,0.9,0.99$.  In all cases $\fl = 0$ corresponds to the Schwarzschild metric and $\fl = 1$ is an extremal black hole with $T = 0$.  We see that the D'Ambrosio-Rovelli and Simpson-Visser scenarios have the greatest suppression, particularly of the high energy photons.  The Bardeen and Hayward scenarios show less suppression and are very similar to each other.  We see that in all cases, the total photon spectrum is very slightly lower than the primary spectrum at the highest energies, but that there is always a large lower energy tail coming from fragmentation, hadronisation and decay.

\subsection{Time Evolution}

As RBHs emit Hawking radiation, energy conservation means that they lose mass at a rate
\begin{align}
\frac{dM}{dt}
    =
    - \sum_i \int dE\,E \frac{d^2 N_i}{dEdt}
    \equiv
    -\frac{\alpha(M,\fl)}{M^2},
\end{align}
where $\alpha$ is the Page function, which depends on the metric through the greybody factors and the black hole temperature.  Since we are only interested in (A) the last $10^3$\,s of the evaporation, (B) $\fl \leq 0.99$ and (C) we assume that only Standard Model fields are emitted, the PBH temperature always exceeds the masses of the emitted particles and the Page function is only a function of $\fl$, $\alpha(M,\fl)\equiv\alpha(\fl)$. 

\begin{figure}
    \centering
    \includegraphics[width=0.49\linewidth]{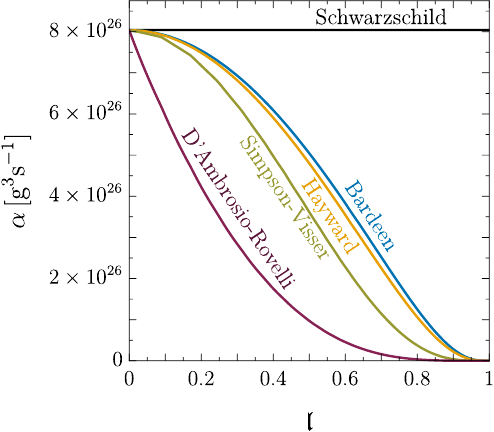}
    \caption{Page functions for RBH metrics assuming massless SM fields. The blue, orange, green and purple curves correspond to Bardeen, Hayward, SV and DR metrics, respectively.}
    \label{fig:PageFunctions}
\end{figure}

In \cref{fig:PageFunctions} we show the Page functions $\alpha(\fl)$ for the various metrics.  In this work we assume that the neutrinos only have two degrees of freedom.
We see that as $\fl$ increases the Page function reduces (as expected since the black hole is becoming cooler) and eventually goes to zero.  The Page function is reduced the most for the D'Ambrosio-Rovelli metric, while Bardeen and Hayward are again very similar.  

So far we have just discussed the Hawking radiation at a given mass.  When we consider the time evolution there is an extra complication.  The physical interpretation of the regularising parameter $l$, and how it evolves with time, depends on the assumed microphysics, which we are not specifying. 
We follow the treatment of Ref.~\cite{Du:2026vxw} and consider two scenarios. The first is the \textit{self-similar} scenario, where $l$ remains proportional to the RBH mass so that the extremality parameter $\fl$ remains a constant. 
The second is the \textit{remnant} scenario, where we assume that the regularising parameter $l$ remains constant, which results in RBHs eventually forming cold remnants that asymptotically approach extremality. The remnant scenario was also studied in~\cite{Davies:2024ysj,Khodadi:2025icd}.

\begin{figure}[t]
  \centering
    \includegraphics[width=0.47\linewidth]{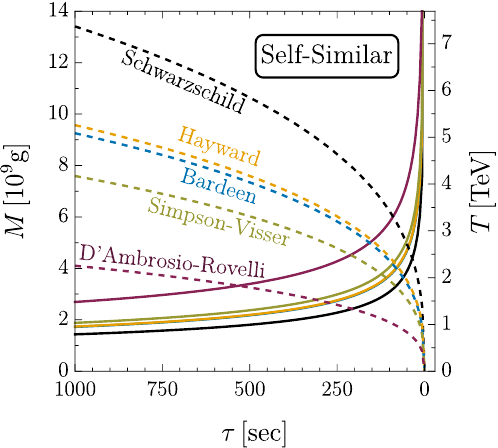} \hspace{0.5cm} 
    \includegraphics[width=0.47\linewidth]{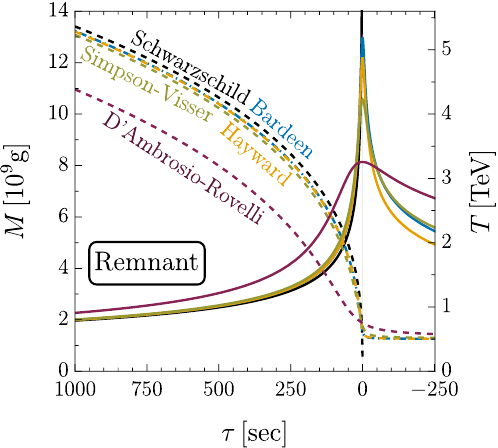}
  \caption{Mass (dashed) and temperature (solid) evolution of a self-similar (left) and remnant (right) RBH as a function of remaining lifetime for Schwarzschild (black), Bardeen (blue), Hayward (yellow), SV (green) and DR (purple) metrics. For the self-similar regular black holes we take $\fl = 0.67$, and for the remnant regular black holes $\Mx=1.25\times10^9$\,g.}
  \label{fig:RBH_M_And_T_Evolution}
\end{figure}

In the self-similar scenario, $\fl$ and the Page function remain constant throughout the evaporation and the differential equation governing the RBH mass evolution can be solved analytically,
\begin{align}
    M(\tau,\fl)
    =
    \left(
    3 \, \alpha(\fl) \,
    \tau
    \right)^{1/3},
\end{align}
where $\tau$ is the time remaining until explosion. In this scenario, the evaporation culminates in an explosion. In \cref{fig:RBH_M_And_T_Evolution} (left) we show the mass and temperature evolution of the different RBHs for $\fl = 0.67$ and for a Schwarzschild black hole. The mass and temperature evolution of a self-similar RBH is qualitatively similar to that of a Schwarzschild black hole. Since the evaporation of an RBH is slower than an equal mass Schwarzschild black hole, for all $\tau$ an RBH is less massive and hotter. The temperature and greybody factors of a D'Ambrosio-Rovelli RBH are the most suppressed for a given $\fl$, which results in D'Ambrosio-Rovelli RBHs being the hottest and most slowly evolving of the self-similar RBHs. By contrast, the Bardeen and Hayward RBHs have the least suppressed Hawking radiation and are the coolest.

In the remnant scenario $l$ is a constant, so as the RBH mass decreases the extremality parameter $\fl$ (which is equal to $3\sqrt{3}l/4M$ for the Bardeen \& Hayward metrics and $l/2M$ for the Simpson-Visser \& D'Ambrosio-Rovelli metrics) increases over time and evolves according to
\begin{align}
    \frac{d\fl}{dt}
    =
    \frac{d\fl}{dM}
    \frac{dM}{dt}
    =
    \frac{\fl\alpha(\fl)}{M^3}
    =
    \frac{\fl^4 \alpha(\fl)}{\Mx^3},
\end{align}
where 
\begin{align}
    \Mx
    =
    \begin{cases}
        \frac{3\sqrt{3}}{4}l,&\text{Bardeen \& Hayward},\\
        \frac{1}{2} l,&\text{Simpson-Visser \& D'Ambrosio-Rovelli,}
    \end{cases}
\end{align}
are the metric dependent masses of extremal RBHs.  The evolution of an RBH in the remnant scenario is then governed by the coupled differential equations
\begin{align}
\label{eq:Remnant_ODE_System}
    \frac{dM}{dt} = -\frac{\alpha(\fl)}{M^2},\qquad
    \frac{d\fl}{dt} = \frac{\fl^4 \alpha(\fl)}{\Mx^3}
    \,.
\end{align}
We assume that initially $M\gg \Mx$ so that $\fl\ll1$. While  $\fl\ll1$, the mass of the RBH decreases and the temperature increases similar to the case of a Schwarzschild black hole. Eventually the mass $M$ approaches the regularising scale $l$ and $\fl$ approaches 1. The temperature then reaches a peak value as the effects of decreasing $M$ and increasing $\fl$ are equal in magnitude. Beyond this peak the cooling effect of increasing $\fl$ dominates and the temperature gradually decreases to zero as the RBH mass asymptotes to the extremal mass $\Mx$.  Since an RBH in the remnant scenario produces a gradually cooling remnant rather than an explosion, we choose to define the effective endpoint of the evaporation to be the time when the RBH achieves an extremality parameter of ${\fl=0.99}$.\footnote{While this choice is in principle arbitrary, as a practical matter \texttt{BlackHawk} only provides Greybody factors for $\fl\leq0.99$.} That is, we say the RBH has become a remnant once $\fl=0.99$.

The coupled ODEs governing the remnant evolution, \cref{eq:Remnant_ODE_System}, can be solved numerically. Given the definition for the effective endpoint of remnant evolution described above, we set $M=\Mx/0.99$ and $\fl=0.99$ as boundary conditions and evolve the system in $\tau$ (i.e., we evolve the system backward in time) until $\fl$ is small. For larger $\tau$ we have $\fl\sim0$ and the mass evolution can be approximated with $\alpha(\fl)\simeq\alpha(0)\equiv\alpha_\text{Schw}$.
We then match the numerical evaluation of the RBH mass at small $\tau$ with the Schwarzschild mass evolution
\begin{align}
    M(\tau)
    \simeq
    \left[
    M_*^3 + 3\alpha_\text{Schw} (\tau-\tau_*)
    \right]^{1/3},\quad \tau>\tau_*
\end{align}
where $M_*$ and $\tau_*$ are the mass and time at which the numerical RBH solution is matched onto the analytic Schwarzschild evolution.\footnote{Note that the system in \cref{eq:Remnant_ODE_System} does not need to be numerically solved for more than one value of $\Mx$. The system of ODEs can be numerically solved for one particular value $\Mx^*$. Then for a generic $\Mx=\lambda \Mx^*$, with $\lambda$ a positive constant, the mass evolution can be obtained by making the replacement $\tau\to \lambda^3 \tau$ within the particular solution found for $\Mx^*$.}

In \cref{fig:RBH_M_And_T_Evolution} (right) we show the mass and temperature of RBHs as functions of $\tau$ for $\Mx=1.25\times10^9$\,g. The Bardeen, Hayward and Simpson-Visser RBHs all have similar masses and temperatures to the Schwarzschild black hole for most of $\tau>0$ until the final seconds before $\tau=0$ where they rapidly approach extremality, peak in temperature at $\tau=0$, and begin cooling. The peak temperatures are 5.2, 4.9, and 4.2 TeV for Bardeen, Hayward and Simpson-Visser, respectively. They then gradually asymptote towards $T\to0$ as $\tau\to-\infty$. The D'Ambrosio-Rovelli RBH is significantly less massive and hotter throughout the $\tau<0$ phase, and peaks at a lower temperature of 3.3 TeV. The origin of the larger departure of the D'Ambrosio-Rovelli behaviour from a Schwarzschild black hole can be seen in the Page function, \cref{fig:PageFunctions}. While the other RBH metrics appear to smoothly recover the Schwarzschild value as $\fl\to0$, the D'Ambrosio-Rovelli Page function drops sharply from $\fl=0$, so the evolution is substantially impacted even for modest values of $\fl$.

\section{Gamma-Ray Observatories}
\label{sec:gamma-ray-observatories}

Gamma-ray observatories are well suited to observing the high energy photons emitted during a black hole explosion, and they set the best limits on the rate of black hole explosions near the Earth.   In this section we discuss two representative gamma-ray observatories, HAWC and CTA South.

The High Altitude Water Cherenkov (HAWC) observatory is a gamma-ray observatory in Mexico. It consists of an array of water Cherenkov detectors that are sensitive to showers of high energy particles produced when a highly energetic gamma ray strikes an atom in the atmosphere~\cite{HAWCPhysicsGoalsAndOverview}. HAWC has been fully operational since 2015 and has searched for black hole explosions with 959 days of data, constraining the local rate of exploding Schwarzschild black holes to $\dot n\lesssim 3400\,\text{pc}^{-3}\text{yr}^{-1}$~\cite{HAWCEBHSearch}. HAWC is sensitive to gamma rays with energies in the range ${10^3\,\text{GeV} \lesssim E \lesssim 5\times10^5\,\text{GeV}}$~\cite{HAWCEffectiveAreas} and has nanosecond timing resolution~\cite{HAWCTimeResolution}. This excellent timing resolution allows us to consider very fine binning of the observed photons (we use bin widths as short as $10^{-6}$\,s).\footnote{While we could bin photons on even shorter time scales, we expect to observe negligibly few photons on time scales of less than $10^{-6}$\,s.}

The Cherenkov Telescope Array (CTA) is under construction and when finished will consist of two observatories: CTA North in the Canary Islands and CTA South in Chile~\cite{CTAOverview1,CTAOverview2}. Each array will consist of dozens of Cherenkov telescopes and will be sensitive to gamma rays with energies in the range $20\,\text{GeV}\lesssim E \lesssim 3\times10^5\,\text{GeV}$. Construction is expected to be completed in 2028-30~\cite{CTADates}. While the performance of CTA is not yet fully understood, many aspects (e.g., the effective area, energy resolution and angular resolution) are expected to substantially improve upon existing gamma-ray telescopes. Each CTA site will consist of several telescopes that can be pointed independently. There is a trade-off where the field of view can be enlarged by pointing the telescopes to focus on different points in the sky (the so-called diverging mode~\cite{CTADivergentMode}) to the detriment of performance, or focussed on one point in the sky to maximise performance while sacrificing field of view, the so-called co-pointing mode. In this work we assume CTA is operating in co-pointing mode.

The HAWC and CTA observatories utilise different technologies for detecting gamma-ray induced showers. HAWC observes Cherenkov radiation produced by shower particles moving through water tanks, whereas CTA directly observes the Cherenkov radiation produced within the atmosphere.
The effective area of CTA South is expected to be larger than HAWC by a factor of several hundred. The angular resolution of CTA is also expected to be smaller than that of HAWC by a factor of 3 -- 10, which helps mitigate background (since analyses reject events that come from a different direction on the sky to the exploding black hole).
However, these improvements in the performance of CTA come with several drawbacks. HAWC has an uptime of close to $100\%$, whereas CTA is expected to have an uptime of only $15\%$. HAWC also has a wide field of view, able to simultaneously observe $\sim3$\,sr, whereas CTA will only be able to observe $\sim0.02$\,sr (in co-pointing mode) at any one time.

For further discussion of gamma-ray telescopes, their relevant specifications for observing black hole explosions and estimation of background rates, see Ref.~\cite{ProbingDarkectors}. There are two other main gamma-ray telescopes that could be considered, LHAASO~\cite{LHAASO1,LHAASO2} (which sets the current best limit on black hole explosions, 181\,pc$^{-3}$\,yr$^{-1}$~\cite{LHAASOBurstRate}) and SWGO~\cite{SWGO}. Ref.~\cite{ProbingDarkectors} finds that HAWC is typically the least sensitive to deviations in the explosion signal and CTA South would typically be the most sensitive. The sensitivities of other comparable gamma-ray telescopes are found to lie somewhere between HAWC and CTA South. For this work we study HAWC and CTA South to bracket the sensitivities of this range of current and upcoming gamma-ray telescopes to the regularity of black holes when observing their explosions.

\section{Analysis}
\label{sec:analysis}

In this section we discuss how an observation of a black hole explosion could be used to probe black hole regularity.  We first discuss the signal at a gamma-ray observatory before turning to our statistical analysis.

\subsection{Gamma Ray Signals from Regular Black Holes}

We now discuss how a black hole explosion may appear at HAWC or CTA South, and how the signal could be binned to probe black hole regularity. We assume that a black hole explodes near the centre of the field of view of a telescope, that the signal from the explosion is identified to have come from a black hole explosion, and that the background rate is negligible.\footnote{The backgrounds at HAWC and CTA South can be made negligible over the duration of observation with a sufficiently high cut for minimum energy. See Ref.~\cite{ProbingDarkectors} for details of the background estimation.}

We bin the signal from a black hole explosion in time, and integrate over photon energies. The number of photons observed by a telescope within a time bin $t\in[t_1,t_2]$ and energy range $E\in[E_\text{min},E_\text{max}]$ is given by
\begin{equation}
    N^\gamma
    =
    \frac{1}{4\pi d^2}
    \int_{E_{\text{min}}}^{E_{\text{max}}}
    \!dE\,
    A_{\text{eff}}^\gamma(E,\theta)
    \int_{t_1}^{t_2}
    \!dt
    \frac{d^2 N_\text{total}^\gamma}{dt dE}
    \,,
    \label{eq:EBHSignal}
\end{equation}
where $d$ is the distance between the Earth and PBH explosion and $A_{\text{eff}}^\gamma$ is the energy and angle dependent effective area of the telescope for photons. We take the HAWC effective area from~\cite{HAWCEffectiveAreas} and the CTA South effective area from~\cite{CTAOverview3}.

For both HAWC and CTA we assume an observation duration of $10^3$\,s in the self-similar scenario and slightly more (until $\fl = 0.99$) in the remnant scenario. To simplify the signal analysis, we choose minimum energy cuts such that the expected number of background events, $N^\text{bg}$, is $\lesssim1$.
For HAWC we set the minimum energy to $E_\text{min}=10^{3.1}$\,GeV,\footnote{The instrument response functions required to estimate the background rate are not all publicly reported for energies much below $10^{3.1}$\,GeV.} which yields $N^\text{bg}\simeq0.43$ expected background events in $10^3$\,s of observation. For CTA South, we choose $E_\text{min}=500$\,GeV which yields $N^\text{bg}\simeq 0.95$.  For observation durations of 10$^3$\,s we can neglect the rotation of the Earth.

For a black hole whose life ends with an explosion (that is, a Schwarzschild black hole or a self-similar RBH) it is convenient to define the time until complete evaporation, $\tau=t_\text{evap}-t$, where at $\tau=0$ the black hole fully evaporates (i.e., $M=M_\text{Pl}$, in this work we do not consider the fate of a black hole after it reaches the Planck scale). An RBH described by the remnant scenario will not fully explode (i.e., the final mass will be significantly above $M_\text{Pl}$) but it will have a time at which the temperature sharply peaks.
Before that time the mass and temperature both roughly follow the Schwarzschild mass and temperature evolution. However, around the time of peak temperature, the increasing regularity parameter $\fl$ competes with the decreasing mass, after which the RBH is close to extremal (i.e., $\fl \sim 1$) and the photon emission is rapidly suppressed. In this scenario it is reasonable to define $\tau$ as the time until peak temperature, $\tau=t_\text{peak}-t$, where $t_\text{peak}$ satisfies $dT/dt|_{t=t_\text{peak}}=0$. We find $t_\text{peak}$ by numerically solving for the time at which $\fl(t_\text{peak})=\fl_\text{peak}$ (note that $\fl$ can be related to the maximum temperature analytically, see \cref{sec:AppendixA}). The values of $\fl_\text{peak}$ are shown in \cref{tab:Table2}. For a remnant RBH there is still photon emission for $\tau<0$, whereas for a Schwarzschild or self-similar black hole there is no photon emission for $\tau<0$.

\begin{table}[t]
    \centering
    \footnotesize
    \renewcommand{\arraystretch}{1.75}
    \begin{tabular}{ccccc}
    \hline\hline
     & Bardeen & Hayward & Simpson-Visser & D'Ambrosio-Rovelli \\
    \hline
    $\fl_\text{peak}$ & 0.794 & 0.770 & 0.707 & 0.667 \\
    $\tau_0\,[$\text{s}$]$ & 0.129 & 0.165 & 1.44 & 8.50 \\
    \hline\hline
\end{tabular}
    \caption{The temperature reaches its maximum value at $\fl=\fl_\text{peak}$. For remnant masses of $\Mx=10^8$\,g the temperature peaks a time $\tau_0$ before the RBH achieves $\fl=0.99$.}
    \label{tab:Table2}
\end{table}

To compare the signals expected from different black hole metrics, we compute the expected number of photons within bins with decadal-spaced bin edges (that is, with bin edges at $\{10^{-6}\,\text{s},10^{-5}\,\text{s},...,10^{2}\,\text{s},10^{3}\,\text{s}\}$). We integrate up to $\tau=10^3$\,s, and for RBHs that form a remnant we count in one bin all photons emitted for $\tau<0$ until $\fl=0.99$. However, the number of photons produced when $\tau<0$ is typically small (since both the greybody factors and temperatures are suppressed).

\begin{figure}[t]
  \centering
    \includegraphics[width=0.47\linewidth]{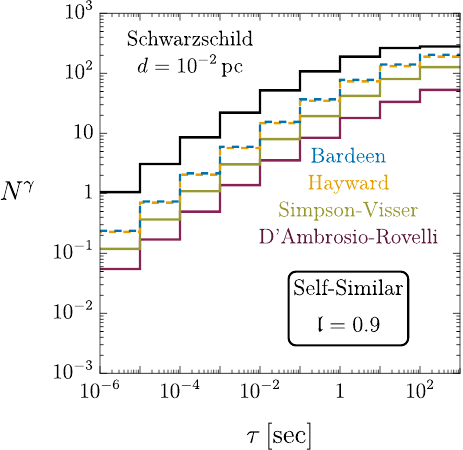} \hspace{0.5cm}
    \includegraphics[width=0.47\linewidth]{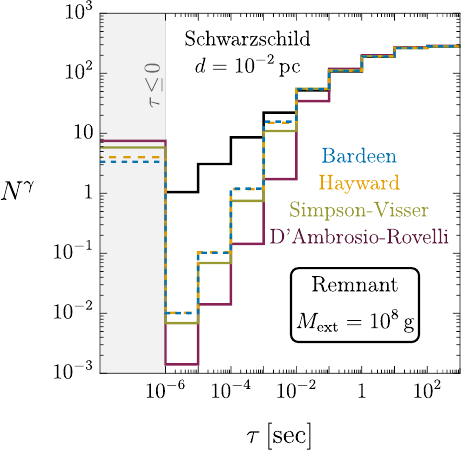}
  \caption{Signals from self-similar black holes with $\fl=0.9$ (left) and remnant black holes with $\Mx=10^8$\,g (right) seen by HAWC at a distance of $0.01$\,pc with $E_\text{min}=10^{3.1}$\,GeV. The signal from a Schwarzschild black hole is shown in black. Photons observed for $\tau<0$ from remnant black holes are shown in the grey shaded bin.}
  \label{fig:HAWC_Bins}
\end{figure}

\Cref{fig:HAWC_Bins} shows typical signals expected from regular black holes under the self-similar (left) and remnant (right) scenarios as observed by HAWC at a distance of $0.01$\,pc. The expected signal from a Schwarzschild explosion (black) is shown for comparison. For all metrics, the signals from self-similar RBHs (shown in the left panel for $\fl=0.9$) tend to have similar shapes to the Schwarzschild explosion. The smaller $\tau$ bins are typically more suppressed (relative to the Schwarzschild signal) than the larger $\tau$ bins. For example, the number of photons observed from a Bardeen black hole with $\fl=0.9$ during the time $10^{-6}\,\text{s}\leq \tau\leq 10^{-5}\,\text{s}$ is around 23\% the photon count from a Schwarzschild black hole over the same time. However, the photon count for $10^2\,\text{s}\leq\tau\leq10^3\,\text{s}$ is around 73\% of the Schwarzschild value. A similar trend is seen for all RBH metrics. We will see that this difference between the overall shapes of the signals expected from Schwarzschild and RBH explosions is crucial for a statistical comparison between these scenarios.

The overall shapes of the remnant signals (shown in the right panel of \cref{fig:HAWC_Bins} for $\Mx=10^8$\,g) are qualitatively different from a Schwarzschild and self-similar signals. For large $\tau$ the extremality parameter is small (since $M\gg\Mx$ corresponds to $\fl\ll1$), so the temperature and greybody factors are Schwarzschild-like and the signals appear identical. As $M$ approaches $\Mx$ and $\fl\to1$, the photon counts observed from an RBH become drastically suppressed relative to the Schwarzschild signal. In \cref{fig:HAWC_Bins} the photons observed for $\tau<0$ are included in the grey shaded bin. 

The time it takes for an RBH to form a remnant after $\tau=0$, which determines how long we integrate the photon flux using \cref{eq:EBHSignal}, depends on the metric. We find that, using our prescription for cutting off the time integration when $\fl=0.99$, the remnant forms at $\tau_\text{rem}=-\tau_0\left(\frac{\Mx}{10^8\,\text{g}}\right)^3$. The metric dependent values of $\tau_0$ are shown in \cref{tab:Table2}. We find that the photon detection rate typically falls off rapidly after the temperature peaks, and becomes negligible before our cut-off time of $\tau_\text{rem}$.

\subsection{Statistical Analysis}\label{sec:StatAnalysis}

We now ask whether the signal from a Schwarzschild black hole explosion could be distinguished from that of a regular black hole using a statistical hypothesis test.
Since no black hole explosion/remnant has yet been observed, we assume a future observation matches the Asimov data set~\cite{Cowan:2010js}.  The Asimov data set is assumed to agree exactly with the signal expected from the Schwarzschild hypothesis. We then compare this Schwarzschild scenario with a particular regular black hole scenario.  In either scenario, the photon bins are subject to statistical fluctuations. We assume that each bin fluctuates independently and with Poisson statistics. This situation, where two hypotheses involving Poisson fluctuating bins are to be compared using the Asimov data set, is described in detail in~\cite{STATS}.

We use the following test statistic\footnote{As shown in~\cite{STATS}, Pearson's $\chi^2$ test statistic can be obtained from \cref{eq:TS} via a Taylor expansion. However, this expansion relies on the counts in all of the bins being large and the differences between the hypotheses in each bin being relatively small. These assumptions do not hold for the signals we are analysing, so we use \cref{eq:TS}.}
\begin{align}
    q
    &=
    -2\sum_i
    o_i\log\left(\frac{N^\gamma_{i,\text{RBH}}}{N^\gamma_{i,\text{Schw}}}\right) - N^\gamma_{i,\text{RBH}} + N^\gamma_{i,\text{Schw}}\\
    &=\label{eq:TS}
    -2\sum_i N^\gamma_{i,\text{Schw}}\log\left(\frac{N^\gamma_{i,\text{RBH}}}{N^\gamma_{i,\text{Schw}}}\right) - N^\gamma_{i,\text{RBH}} + N^\gamma_{i,\text{Schw}}\,,
\end{align}
where $i$ indexes the photon bins, $o_i$ is the observed number of photons in bin $i$, $N^\gamma_{i,\text{Schw}}$ is the expected number of photons in bin $i$ for a Schwarzschild explosion, and $N^\gamma_{i,\text{RBH}}$ is the expected number of photons in bin $i$ for an RBH. In the second line we implement the Asimov prescription by assuming $o_i=N^\gamma_{i,\text{Schw}}$. We note that for $\tau<0$ the Schwarzschild signal gives zero counts, but since $\lim\limits_{x\to0}(x\log x)=0$ we see that Schwarzschild bins with zeros do not lead to divergences.  
Following the application of Wilks' theorem~\cite{Wilks:1938dza} (described in~\cite{STATS}), RBHs which lead to $q > 2.71$ can be excluded at the 95\% confidence level.

Finally, we note that the distance to a black hole is unknown in both the Schwarzschild and regular hypotheses. We assume the signal originates from a Schwarzschild black hole at some fixed distance $\dSc$, and consider the distance to an RBH to be unknown. We then compute $q$ over a range of distances, which amounts to uniformly re-scaling the bins $N^\gamma_{i,\text{RBH}}$ by $(\dSc/d_\text{RBH})^2$.  A given RBH scenario can then be excluded at the 95\% confidence level for a given $\dSc$ if the minimum value of $q$ over these different distances, $q_\text{min}$, satisfies $q_\text{min} > 2.71$.

\section{Results}
\label{sec:ResultsAndDiscussion}
In this section we present the constraints that HAWC and CTA South could place on black hole regularity if they observed an exploding Schwarzschild black hole.

\begin{figure}[t]
  \centering
  \setlength{\tabcolsep}{2pt}
  \begin{tabular}{cc}
    \includegraphics[width=0.49\textwidth]{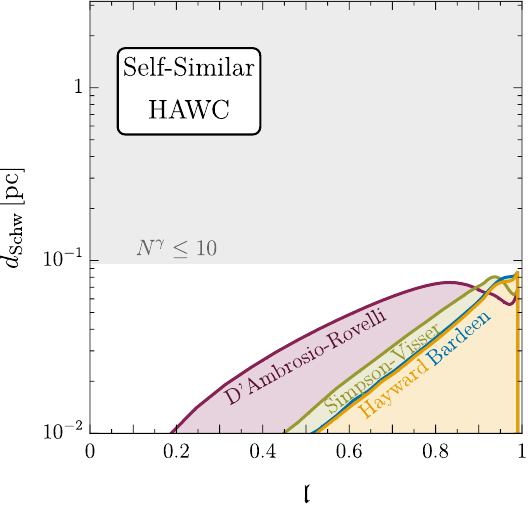} &
    \includegraphics[width=0.49\textwidth]{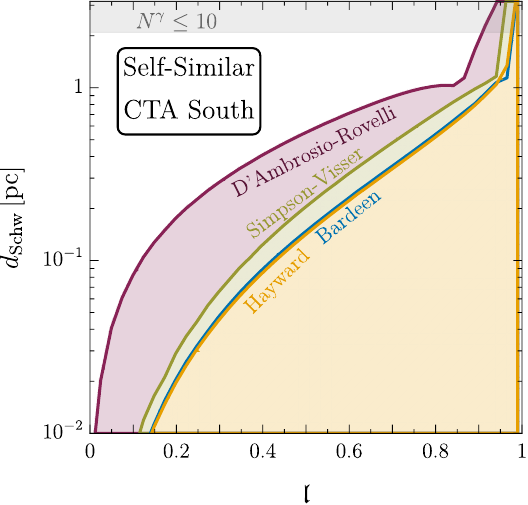} \\
    \includegraphics[width=0.49\textwidth]{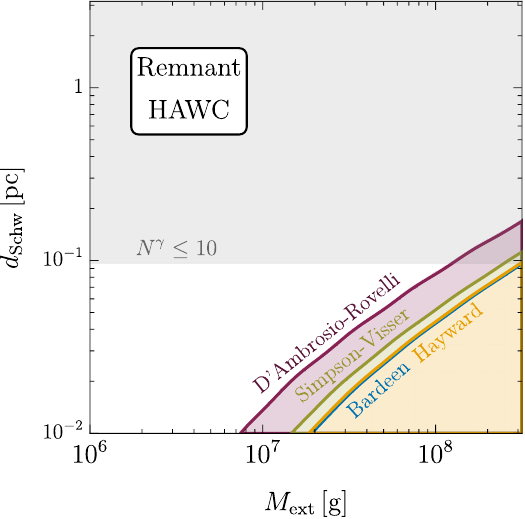} &
    {\includegraphics[width=0.49\textwidth]{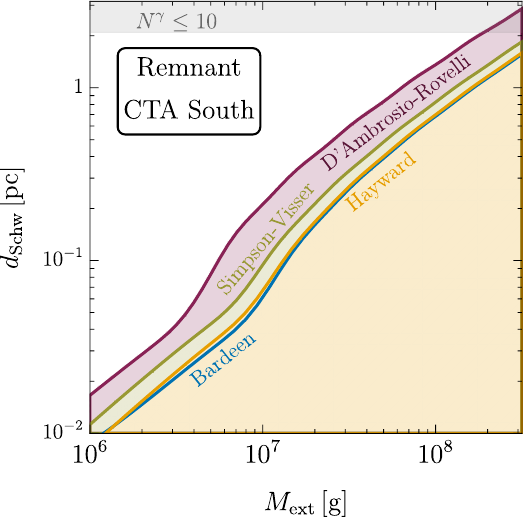}} \\
  \end{tabular}
  \caption{The regular black hole parameter spaces that can be probed for self-similar (top row) and remnant (bottom row) scenarios by HAWC (left column) and CTA South (right column).}
  \label{fig:Results}
\end{figure}
In \cref{fig:Results} we show the 95\% exclusion regions for the self-similar (top row) and remnant (bottom row) scenarios assuming a Schwarzschild black hole explosion. We show the exclusion regions for an observation by HAWC (left column) and CTA South (right column).
For the self-similar RBHs we see that larger values of $\fl$ can be probed up to larger distances while smaller values of $\fl$ are only accessible at smaller values of $d_\text{Schw}$. At both HAWC and CTA the D'Ambrosio-Rovelli RBH can be probed to significantly lower $\fl$ than the other RBHs studied. For example, at $\dSc=10^{-2}\,$pc HAWC is sensitive to $\fl\gtrsim 0.52$ for Bardeen and Hayward RBHs, whereas $\fl\gtrsim 0.19$ can be probed for the D'Ambrosio-Rovelli RBH. Note that since \texttt{BlackHawk} only tabulates greybody factors for $\fl\leq0.99$ our exclusion regions only extend to $\fl\leq0.99$. The small dip in the HAWC sensitivity near $\fl\sim0.95$ for the D'Ambrosio-Rovelli and Simpson-Visser RBHs is due to the time-binned photon counts for the RBH and Schwarzschild explosions having similar shapes at small $\tau$. So for $\fl\sim0.95$ the small-$\tau$ bins happen to more effectively fit the Schwarzschild signal when the test statistic is minimised with respect to the RBH distance. However, the coincidence between the Schwarzschild and RBH bins depends on the details of the telescope, and an analogous loss in sensitivity near $\fl\sim0.95$ is not seen at CTA. Instead, CTA becomes significantly more sensitive as $\fl\to1$, since the slower RBH evolution leads to more uniform photon counts among time bins. A similar spike in the HAWC sensitivity for $\fl\gtrsim0.99$ might be expected.

Due to CTA South's larger effective area that extends across a wider range of energies than HAWC, it should collect $\sim 470$ times more photons than HAWC from a Schwarzschild explosion at a given distance. This results in CTA having a comparable sensitivity to HAWC for explosions that are substantially more distant. For example, at $\dSc=10^{-2}\,$pc HAWC is sensitive to Bardeen and Hayward RBHs with $\fl\gtrsim0.52$, whereas CTA could probe $\fl\gtrsim0.52$ at $\dSc\lesssim0.16\,$pc.

HAWC is expected to observe a total of 10 photons from a Schwarzschild explosion at $\dSc=9.64\times10^{-2}\,$pc, and CTA at $\dSc=2.09\,$pc. Since we assume a telescope can  correctly identify a black hole explosion as the source of the observed photons, we require that at least 10 photons are observed for Schwarzschild explosions. Distances that yield fewer than 10 photons are shaded grey in \cref{fig:Results}.

For remnant RBHs, we see that there is greater sensitivity to larger remnant masses. This can be understood by noting that after the temperature peaks when the mass approaches $\Mx$, the subsequent photon emission is drastically reduced. For larger values of $\Mx$ the initial phase of explosive Schwarzschild-like evaporation (i.e., when $\fl\ll1$) ends at lower temperature, and bins at small $\tau$ are reduced by the cooling effect of being close to extremality (i.e., $\fl\sim1$). Note that the exclusion limits can be continued to larger values of $\Mx$ for distances where at least 10 photons would be observed.
Note also that smaller values of $\Mx$ yield faster transitions from Schwarzschild-like evolution to remnant formation. For example, for $\Mx \lesssim10^{5}\,$g the formation of the remnant is so quick that the explosion ends at $\tau\lesssim10^{-6}\,$s and very few photons are emitted. This explains the loss of sensitivity for smaller $\Mx$.

In this work we have asked whether black hole regularity could be probed by the direct observation of a black hole explosion. Another approach to constraining black hole regularity is to use images of the supermassive black holes M87$^*$ and Sagittarius A$^* $ obtained by the Event Horizon Telescope (EHT)~\cite{EventHorizonTelescope:2019dse,EHTSagAStar}. Ref.~\cite{RBHTestAtEHT} places constraints on a wide range of non-standard black hole metrics (including Bardeen, Hayward and Simpson-Visser) using the EHT image of Sagittarius A$^*$. Similarly, Ref.~\cite{RBHTestAtEHT2} uses the images of Sagittarius A$^*$ and M87$^*$ to place constraints on the extremality parameter $l$ (or equivalently, on $\fl$ since $\fl\propto l/M$ and the mass is essentially constant with respect to time) for Bardeen and Hayward metrics. It was found that if Sagittarius A$^*$ is described by the Bardeen metric, then $\fl\gtrsim 0.87$ is excluded to $2\sigma$. None of the other $2\sigma$ exclusions are more stringent than requiring that the RBH not be super-extremal (i.e., $\fl\leq1$). However, we do not include this constraint in \cref{fig:Results} since it is unclear whether this constraint on the Bardeen description of Sagittarius A$^*$ should apply for the self-similar Bardeen RBHs we study in this work. Extrapolating the constraint that $\fl\lesssim 0.87$ (obtained from Sagittarius A$^*$, with a mass of $4.3\times10^6\,M_\odot$~\cite{SagittariusAStarMass}) to the case of an exploding, self-similar Bardeen RBH with a mass $\lesssim 10^{10}\,$g would rely on the assumption that the regulating parameter $\fl$ takes the same value for all black holes across a range of masses spanning roughly 30 orders of magnitude. Note that for the remnant scenario, the EHT images can at best probe values of $\Mx$ on the order of the supermassive black hole masses, which are roughly 30 orders of magnitude larger than the values of $\Mx$ that could be effectively probed by gamma ray telescopes.

\section{Conclusions}
\label{sec:conclusions}

In this work we compute the constraints that could be placed on a variety of regular black hole spacetimes if an exploding Schwarzschild black hole is observed by the HAWC or CTA South telescopes. We consider two scenarios for the evolution of regular black holes: the \textit{self-similar} scenario, where the regulating mass scale is proportional to the mass of the black hole and evolution ends in an explosion, and the \textit{remnant} scenario, where the regulating mass scale is a constant and evolution results in a massive remnant that asymptotically approaches zero temperature.

We compute the Hawking spectra for regular black holes using \texttt{BlackHawk}~\cite{BlackHawkV3} and \texttt{HDMSpectra}~\cite{Bauer:2020jay}, characterise the observed gamma ray signals at HAWC and CTA South, and perform hypothesis tests to determine the expected reach on the regulating parameters for self-similar and remnant scenarios. We find that HAWC and CTA South could probe a wide range of regularity parameters that cannot be probed by other means for the regular black hole spacetimes in both self-similar and remnant scenarios.

Overall, we see that the observation of a black hole explosion could provide a unique probe of the spacetime structure of black hole interiors, which are otherwise hidden by the event horizon, and shed light on the singularity problem of general relativity.

\section*{Acknowledgements}

MJB’s work is supported by the US-NSF grant PHY-2609796 and AT's is supported by the US-NSF grant PHY-2609766 and by an Alfred P. Sloan research fellowship.

\appendix
\section{Exact Results for the Temperature Evolution in the Remnant Scenario}
\label[appendix]{sec:AppendixA}
The temperatures of Bardeen, Hayward, Simpson-Visser and D'Ambrosio-Rovelli black holes are given in \cref{tab:Metrics} as functions of $M, \fl$, and $r_H$. The time evolution of the temperature in the remnant scenario can be expressed as
\begin{align}
    \dot T
    &=
    \frac{\partial T}{\partial M}
    \dot M
    +
    \frac{\partial T}{\partial \frak l}
    \dot{\frak l}
    +
    \frac{\partial T}{\partial r_H}
    \left[\frac{\partial r_H}{\partial M}
    \dot M
    +
    \frac{\partial r_H}{\partial \frak l}
    \dot{\frak l}
    \right]\\ \label{eq:DotTemp}
    &=
    \frac{\fl\, \alpha(\fl)}{M^3}
    \left[
    \frac{\partial T}{\partial {\frak l}}
    +
    \frac{\partial T}{\partial r_H}
    \frac{\partial r_H}{\partial {\frak l}}
    \right]
    -
    \frac{\alpha(\fl)}{M^2}
    \left[
    \frac{\partial T}{\partial M}
    +
    \frac{\partial T}{\partial r_H}
    \frac{\partial r_H}{\partial M}
    \right],
\end{align}
where in the second line we used $\dot M = -\frac{\alpha(\fl)}{M^2}$ and $\dot \fl =\frac{\fl\, \alpha(\fl)}{M^3}$, which follow from \cref{eq:Remnant_ODE_System} and $M=\Mx/\fl$.
For the Bardeen and Hayward temperatures \cref{eq:DotTemp} requires explicit expressions for $r_H$ as functions of $M$ and $\fl$. The outer horizon radius for the Hayward metric is given by the largest real solution of the algebraic relation $r_H^3 = 2M r_H^2 -\dfrac{32}{27}M^3\fl^2$, which yields~\cite{Molina:2021hgx}
\begin{align}
    r_H^\text{Hayward}(M,\fl)
    =
    \frac{2M}{3}\left[
        1+2\cos\left(
            \frac{2}{3}\arcsin(\fl)
        \right)
    \right],
\end{align}
where $\arcsin (\fl)\in[0,\pi/2]$ for $\fl\in[0,1]$. We adapt the method used in~\cite{Molina:2021hgx} to find the Bardeen horizon, which is largest positive, real solution for the algebraic relation $2Mr_H^2 = \left(r_H^2 +\frac{16}{27}M^2\fl^2\right)^{3/2}$.
For the Bardeen metric we find
\begin{align}
    r_H^\text{Bardeen}(M,\fl)
    =
    \frac{2M}{3}\left[
    \frac{9-4\,\frak l^2}{3}
    +
    2b^{1/2}(\fl)
    \cos\left(
    \frac{1}{3}\arccos\left(\frac{27-36\,\frak l^2+8\,\frak l^4}{b^{3/2}(\fl)}\right)
    \right)\right]^{1/2},
\end{align}
where $b(\fl)=9-8\fl^2$ and (noting that $-1\leq\frac{27-36\,\frak l^2+8\,\frak l^4}{b^{3/2}(\fl)}\leq1$ for $\fl\in[0,1]$), $\arccos$ takes values in the principal range $[0,\pi]$. Both the Hayward and Bardeen horizon radii recover the Schwarzschild radius $r_H\to2M$ for $\fl\to0$.\\
Combining these expressions for $r_H$ with the temperatures in \cref{tab:Metrics} and \cref{eq:DotTemp}, we find that the time evolution for the RBH temperatures are
\begin{align}
\dot T(M,\fl)
=
\begin{cases}
    \frac{\alpha(\fl)\left(3r_H^2-16\mathfrak{l}^2M^2\right)}{54\pi M^2 r_H^4\sqrt{1-\mathfrak{l}^2}}\left[3\sqrt{1-\mathfrak{l}^2}\left(1+2\cos\phi\right)+4\,\mathfrak{l}\sin\phi\right]
    & \text{Hayward}\vspace{1.5mm}\\
    \dfrac{\alpha(\fl)\left(1-2\mathfrak{l}^2\right)}{8\pi M^4\sqrt{1-\mathfrak{l}^2}}
    & \text{SV}\vspace{1.5mm}\\
    \dfrac{\alpha(\fl)\left(2-3\mathfrak{l}\right)}{16\pi M^4\sqrt{1-\mathfrak{l}}}
    & \text{DR}
\end{cases}
\end{align}
where for the Hayward metric $\phi= \frac{2}{3}\arcsin(\fl)$. For the Bardeen metric, we have
\begin{align}
\dot T(M,\fl)
=
\frac{\alpha(\fl)}{r_H^2 M^2}
\frac
 {
     \Biggl[729\,r_H^4-3024\,\mathfrak{l}^2M^2r_H^2-512\,\mathfrak{l}^4M^4\Biggr]
     \Biggl[9 b^{1/2}+3\left(b+9\right)\cos\theta+\dfrac{8\,\mathfrak{l}^3\sin\theta}{\sqrt{1-\mathfrak{l}^2}}\Biggr]
 }{
     6\sqrt{3}\,\pi \left(27r_H^2+16\mathfrak{l}^2M^2\right)^2\left[\dfrac{b^2+9b}{2}+6\,b^{3/2}\cos\theta\right]^{1/2}
 },
\end{align}
where $\theta(\mathfrak{l}) = \frac{1}{3}\arccos\!\left[\frac{b^2+18b-27}{8\,b^{3/2}}\right]\in[0,\frac{\pi}{3}]$. In all cases the Schwarzschild value $\dot T_\text{Schw}=\frac{\alpha}{8\pi M^4}$ $=\frac{\alpha}{2\pi M^2r_H^2}$ is recovered in the limit $\fl\to0$. 

The values of $\fl$ at which the RBH temperatures peak are given by solving $\dot T=0$. This occurs at $\fl_\text{peak}=1/\sqrt2\simeq0.707$ for Simpson-Visser, and at $\fl_\text{peak}=2/3\simeq0.667$ for D'Ambrosio-Rovelli. For Hayward setting $\dot T=0$ yields the algebraic relation
\begin{align}
    \fl
    =
    \frac{1}{2\sqrt{3}}
    \left[1+2\cos\left(\frac{2}{3}\arcsin(\frak l)\right)\right],
\end{align}
with the solution $\fl_\text{peak}=\frac{4}{3\sqrt{3}}\simeq0.770$. For Bardeen the condition $\dot T=0$ yields
\begin{align}
    \fl^2
    =
    \frac{\sqrt{57}-7}{16}\;  \left[\,9-4\frak l^{2}+6b^{1/2}\,  \cos\!\left[\frac{1}{3}\arccos\!\left(\frac{27-36\frak l^{2}+8\frak l^{4}}{b^{3/2}}\right)\right]\right]
\end{align}
with real, positive solution $\fl_\text{peak}=\frac{\sqrt{63-3\sqrt{57}}}{8}\simeq0.794$.

\bibliographystyle{JHEP}
\bibliography{refs}

\end{document}